\documentclass{iopjournal}
\usepackage[T1]{fontenc}
\usepackage{amsmath,amssymb, amsthm}

\renewcommand{\articletype}[1]{%
    {\vspace*{-8mm}\noindent\Large\sffamily
    Journal of Statistical Mechanics: Theory and Experiment\par}
    \vspace*{8mm}
    \noindent{\scriptsize\sffamily\bfseries\MakeUppercase{#1}}
}

\begin{document}
\articletype{Paper}

\title{Collective patterns of trust under reinforcement and decay}


\author{Ksenija \'{C}irakovi\'c, Darja Cvetkovi\'{c}, Ana Vrani\'{c}, Du\v{s}an Vudragovi\'{c}, Aleksandar Toma\v{s}evi\'{c}, Marija Mitrovi\'{c} Dankulov, Boris Stupovski$^{*}$}\\
\affil{Institute of Physics Belgrade, University of Belgrade,
Pregrevica 118, 11080 Belgrade, Serbia}\\
\affil{$^{*}$ Author to whom any correspondence should be addressed.}

\email{bstupov@ipb.ac.rs}\\
\begin{abstract}
Trust develops through repeated interactions. However, the number of relationships that an individual can maintain is constrained by the available opportunities for interaction. How these constraints shape the distribution of trust as the social circle of a person expands still remains mostly unknown. In this work we introduce a stochastic model in which a fixed number of interactions is randomly distributed among neighbors at each time step. Interactions reinforce trust in selected neighbors, while trust in inactive relationships decays. We derive a Markov chain for the number of neighbors at each trust level using the permutation symmetry of the dynamics. We establish upper bounds on both the number of positive-trust relationships and the total trust, independent of neighborhood size. Our analytical and numerical analysis shows that, as the neighborhood grows, the stationary distribution concentrates on a single macroscopic configuration. We demonstrate how the interplay between reinforcement, decay, and limited interaction opportunities gives rise to predictable collective patterns of trust despite the continuous turnover of individual relationships. Understanding how stable patterns of trust emerge from changing individual relationships is essential for identifying the conditions under which growing social systems can sustain trust and cooperation. Our work provides a theoretical foundation for investigating how limited interaction opportunities constrain these processes.
\end{abstract}

\section{Introduction}

Social systems exhibit collective behavior that emerges from repeated interactions among individuals~\cite{sen_social}. Statistical physics provides a framework for relating the distribution and fluctuations of collective observables to the structure of the interaction network and the microscopic rules governing its dynamics~\cite{santo_social}. In the voter model, for example, an individual adopts the opinion of a randomly chosen neighbor. Repeated local copying can lead to consensus, and the time needed to reach it depends on the network structure~\cite{santo_social}. In bounded-confidence models, individuals exchange opinions only with neighbors whose views are sufficiently close to their own. When the confidence bound decreases over time, different groups can converge to different opinions~\cite{morarescu_opinion_2011}. 

Collective trust concerns the expectation, shared among members of a group, that they can rely on one another. One aspect of this broader phenomenon is how individual members distribute trust among the people with whom they interact. Trust is directional: the trust that one person places in another can differ from the trust received in return. Even two individuals with the same number of neighbors and the same total outgoing trust may sustain quite different patterns of relationships. One may concentrate trust in a few strong ties, while the other distributes it across many weaker ones. The number of outgoing ties at each trust level distinguishes these patterns and provides a neighborhood-scale observable whose dynamics we can study.

Empirical studies of human communication suggest that individuals maintain a limited number of active relationships despite changes in the composition of their social networks \cite{miritello2013limited}. Individuals also differ in how they allocate their communication effort among their partners \cite{iniguez2023universal}. These patterns of allocation, known as social signatures, can persist over time despite substantial turnover in the identities of communication partners \cite{saramaki2014persistence}. The frequency of repeated interactions also distinguishes social systems with similar network structures. A comparison of empirical and simulated online forums revealed a core--periphery structure in both systems, although repeated interactions between the same partners were less frequent in the simulations \cite{tomasevic_forum_2026}. These observations raise the question of how stable distributions of relationship strength can emerge when individual relationships change over time.

Existing models capture several ways in which interaction history enters the description of trust. Bayesian reputation systems aggregate evaluations from multiple participants to estimate the reputation of a recipient~\cite{josang_continuous_2008}. Interaction-based measures on Twitter assign directed weights according to how a user distributes mentions and retweets among other users~\cite{lumbreras_applying_2012}. Dynamic trust models account for the time elapsed since an interaction by allowing the influence of past experience to decay during inactivity~\cite{adewuyi_ctrust_2019}. At the group scale, agent-based models have explored how social influence shapes trust dynamics in digital communities~\cite{kumar_digital_2022}. Here we bring together two features of these approaches: the allocation of contacts across partners and the decay of trust between contacts. How does the number of available partners affect the amount and distribution of trust that an individual can sustain with a fixed interaction budget?

We address this question with a stochastic model in which each agent makes $p$ independent, uniform selections with replacement from its $n$ neighbors at each time step. Each selection increases the trust assigned to the selected neighbor by $a$ levels, up to a fixed maximum $k-1$. Trust in each unselected neighbor decreases by one level, down to zero. The choices made by other agents do not enter this update, so the outgoing ties of a single agent form an autonomous stochastic process. Within that neighborhood, the ties are coupled through the shared interaction budget: repeated selection of one partner leaves fewer opportunities to renew the others. Since the update rule is invariant under permutations of neighbor labels, aggregating the full state (the trust assigned to each neighbor) into the numbers of ties at each trust level yields again a Markov chain.

We show that, at fixed interaction budget, reward, and maximum trust level, the number of positive-trust ties is bounded independently of $n$. As the neighborhood grows, it therefore becomes increasingly likely that a step selects $p$ distinct neighbors whose trust is currently zero. Each such step creates a new group of ties at level $a$, while previously reinforced ties descend through the lower levels. In the large-$n$ limit, the stationary distribution concentrates on a profile with $p$ ties at each level from $1$ to $a$ and all remaining ties at zero. The mean total outgoing trust approaches $pa(a+1)/2$. The identities of the trusted partners continue to change even as the numbers of ties at each trust level become predictable. 

\section{Model and exact neighborhood dynamics}
\label{sec:model-dynamics}

We represent the possible contacts between agents by a fixed, undirected
graph. Each edge $\{i,j\}$ carries two directed trust variables:
$T_{ij}$ is the trust that agent $i$ places in agent $j$, and $T_{ji}$
is the trust that $j$ places in $i$. For example, if agent~1 has two
neighbors, agents~2 and~3, its outgoing trust is described by the pair
$(T_{12},T_{13})$. When agent~1 selects agent~2 for contact, it
reinforces $T_{12}$. The evolution of $T_{21}$ depends on the contacts
selected by agent~2. Thus, our model treats trust as bi-directional. 

Each agent chooses its contacts independently of the choices made by
other agents. The outgoing ties of a given agent therefore form an
autonomous stochastic process. These ties are coupled because they
share the same interaction budget: each selection allocated to one
neighbor leaves one fewer selection available for the others. We can
thus study the joint dynamics of outgoing trust exactly by following a
single agent of degree $n$. We label its neighbors $j=1,\ldots,n$ and
write $T_j(t)$ for the trust it assigns to neighbor $j$ at time $t$.

\subsection{Microscopic transition kernel}
\label{subsec:microscopic-kernel}

Time advances in discrete steps, and each tie takes one of $k$ integer
trust levels, $T_j(t)\in\{0,\ldots,k-1\}$. At each step, the focal
agent makes $p$ independent, uniform draws from its $n$ neighbors,
where $1\leq p<n$. The draws are made with replacement, so a neighbor
may be selected several times in the same step. Each selection increases
trust in that neighbor by $a$ levels, where $1\leq a\leq k-1$, up to
the maximum level $k-1$. Trust in each neighbor that receives no contact
during the step decreases by one level, down to zero.

The microscopic state records the trust assigned to each labeled
neighbor,
\begin{equation}
  S(t)=(T_1(t),\ldots,T_n(t))\in\Omega,
  \qquad
  \Omega=\{0,\ldots,k-1\}^{n}.
  \label{eq:trust-microstate}
\end{equation}
Let $\eta_j$ denote the number of times neighbor $j$ is selected in
one step. Given the current state $S(t)=s$ and the selection vector
$\boldsymbol{\eta}=(\eta_1,\ldots,\eta_n)$, the next state is
$S(t+1)=F(s,\boldsymbol{\eta})$, with
\begin{equation}
  F_j(s,\boldsymbol{\eta})=
  \begin{cases}
    \min\{s_j+a\eta_j,k-1\}, & \eta_j\geq 1,\\[2pt]
    \max\{s_j-1,0\},         & \eta_j=0.
  \end{cases}
  \label{eq:trust-update}
\end{equation}
For example, suppose that $n=3$, $k=4$, $p=2$, and $a=1$. If the
current state is $(1,2,0)$ and both draws select the first neighbor,
then $\boldsymbol{\eta}=(2,0,0)$ and the next state is $(3,1,0)$.
The first tie receives two increments, the second loses one level,
and the third remains at zero.

The selection counts sum to $p$. Their admissible values and
probabilities are
\begin{equation}
  E(p,n)=
  \left\{\boldsymbol{\eta}\in\{0,\ldots,p\}^{n}:
  \sum_{j=1}^{n}\eta_j=p\right\},
  \qquad
  w(\boldsymbol{\eta})=
  \frac{p!}{n^p\prod_{j=1}^{n}\eta_j!}.
  \label{eq:trust-selection}
\end{equation}
Since the draws at each step are independent of previous draws, $S(t)$
is a discrete-time Markov chain~\cite{banisch_agent_2012,banisch_probabilistic_2014}. Different selection vectors can produce
the same final state. Summing over all selections that take $s$ to $s'$
gives the microscopic transition kernel
\begin{equation}
  P(s,s')
  =\Pr\!\left[S(t+1)=s'\mid S(t)=s\right]
  =\sum_{\boldsymbol{\eta}\in E(p,n)}
    w(\boldsymbol{\eta})\,
    \mathbf{1}_{\{F(s,\boldsymbol{\eta})=s'\}} .
  \label{eq:trust-micro-kernel}
\end{equation}
Writing $v_t(s)=\Pr[S(t)=s]$ as a row vector, the probability
distribution evolves according to $v_{t+1}=v_tP$.

\subsection{Exact occupancy dynamics}
\label{subsec:occupancy-dynamics}

The microscopic description distinguishes neighbors by identity.
To describe how trust is distributed across the neighborhood, we count
how many ties occupy each trust level~\cite{lorenz_consensus_2006}. For a microscopic state $s$, let
\begin{equation}
  c_\ell(s)=\bigl|\{j:s_j=\ell\}\bigr|,
  \qquad
  C(s)=(c_0(s),\ldots,c_{k-1}(s)).
  \label{eq:trust-occupancy}
\end{equation}
The vector $C(s)$ defines the occupancy macrostate. For example, with
$n=3$ neighbors and $k=3$ trust levels, the microscopic states
$(0,0,1)$, $(0,1,0)$, and $(1,0,0)$ all have occupancy $C=(2,1,0)$, i.e.,
two neighbors are at level zero and one is at level one. Likewise, the
six permutations of $(0,1,2)$ all have occupancy $C=(1,1,1)$.

In this example, the $27$ labeled states give rise to $10$ distinct
occupancy vectors. In general, there are $k^n$ labeled states, whereas
the possible occupancies are the nonnegative integer solutions of
$\sum_{\ell=0}^{k-1}c_\ell=n$. Hence
\begin{equation}
  \mathcal{C}_n=
  \left\{(c_0,\ldots,c_{k-1})\in\mathbb{Z}_{\geq 0}^{k}:
  \sum_{\ell=0}^{k-1}c_\ell=n\right\},
  \qquad
  |\mathcal{C}_n|=\binom{n+k-1}{k-1}.
  \label{eq:trust-occupancy-space}
\end{equation}

The occupancy vector contains all the information needed to predict
the occupancy at the next step~\cite{allen2010introduction}. To see why, return to the three labeled
states with occupancy $(2,1,0)$. In each state, a single draw selects
a level-zero tie with probability $2/3$ and the level-one tie with
probability $1/3$. For multiple draws, relabeling the neighbors also
preserves the probabilities of selecting the same neighbor more than
once. Since reinforcement and decay depend only on a tie's current
level and its number of selections, relabeling leaves the distribution
of the next occupancy unchanged~\cite{simon_exact_2011,banisch_markov_2015}.

Formally, let $\sigma$ be a permutation of the neighbor labels, acting
on a microscopic state by $(\sigma s)_j=s_{\sigma^{-1}(j)}$. Uniform
selection and the update rule in Eq.~\eqref{eq:trust-update} imply
\begin{equation}
  P(\sigma s,\sigma s')=P(s,s')
  \qquad\text{for all }s,s'\in\Omega .
  \label{eq:trust-permutation}
\end{equation}
All microscopic states with occupancy $C$ are permutations of one
another. Let $\mathcal{L}_C=\{s\in\Omega:C(s)=C\}$ denote this set.
For any two representatives $s,\tilde{s}\in\mathcal{L}_C$ and any
destination occupancy $D$, Eq.~\eqref{eq:trust-permutation} gives
\begin{equation}
  P_n(C,D)
  :=\sum_{y\in\mathcal{L}_D}P(s,y)
   =\sum_{y\in\mathcal{L}_D}P(\tilde{s},y).
  \label{eq:trust-occupancy-kernel}
\end{equation}
The transition probability $P_n(C,D)$ is therefore determined by $C$
and $D$ alone. This property, known as strong
lumpability~\cite{kemeny1976finite,banisch2015markov,
khudabukhsh_approximate_2019}, makes the occupancy process
$C(t)=C(S(t))$ a Markov chain for any initial distribution
(see section~S1 of the Supporting Information, hereafter SI).

\section{Numerical construction of the macrostate chain}
\label{sec:numerical-construction}

We construct the macrostate transition matrix $P_n$ defined in
Eq.~\eqref{eq:trust-occupancy-kernel} by generating its rows as
macrostates are discovered. For each current occupancy $C$, we calculate
all destinations $D$ with $P_n(C,D)>0$ and their transition
probabilities. This way we identify
the states reachable in one step and obtain the nonzero entries of the
matrix row associated with $C$.

\subsection{Direct calculation of transition probabilities}
\label{subsec:direct-transitions}

A transition can be calculated from the occupancies by recording how
many neighbors at each trust level receive a given number of selections.
Let $m_{\ell q}$ denote the number of neighbors initially at level
$\ell$ that are selected exactly $q$ times during one step, with
$1\leq q\leq p$. The number of distinct selected neighbors at level
$\ell$ is $d_\ell=\sum_{q=1}^{p}m_{\ell q}$. For a current macrostate
$C=(c_0,\ldots,c_{k-1})$, a selection pattern
$m=(m_{\ell q})$ is feasible if
\begin{equation}
  d_\ell\leq c_\ell \quad\text{for every }\ell,
  \qquad
  \sum_{\ell=0}^{k-1}\sum_{q=1}^{p}q\,m_{\ell q}=p.
  \label{eq:feasible-selection-pattern}
\end{equation}
This representation distinguishes, for example, two selections of the
same neighbor from one selection each of two neighbors at the same
trust level. The distinction matters because these events can produce
different destination occupancies.

Each of the $n^p$ ordered sequences of draws has probability $n^{-p}$.
Counting the sequences that realize a given pattern gives
\begin{equation}
  w(m\mid C)
  =
  \frac{p!}{n^p}
  \prod_{\ell=0}^{k-1}
  \frac{c_\ell!}
       {(c_\ell-d_\ell)!
        \displaystyle\prod_{q=1}^{p}m_{\ell q}!\,(q!)^{m_{\ell q}}}.
  \label{eq:macro-pattern-weight}
\end{equation}
The factor $\frac{c_\ell!}{(c_\ell-d_\ell)!}$ accounts for the choice of
distinct neighbors at level $\ell$. The factors $m_{\ell q}!$ account
for neighbors receiving the same number of selections, and the factors
$q!$ account for repeated draws of each such neighbor. We evaluate the
factorials in logarithmic form using the log-gamma function.

Given $m$, the $c_\ell-d_\ell$ unselected neighbors at level $\ell$
move to $\max\{\ell-1,0\}$, while each neighbor selected $q$ times
moves to $\min\{\ell+aq,k-1\}$. The resulting number of neighbors at
level $r$ is therefore
\begin{equation}
\begin{aligned}
  D_r(C,m)
  ={}&\sum_{\ell=0}^{k-1}
       (c_\ell-d_\ell)\,
       \mathbf{1}_{\{r=\max\{\ell-1,0\}\}}\\
     &+\sum_{\ell=0}^{k-1}\sum_{q=1}^{p}
       m_{\ell q}\,
       \mathbf{1}_{\{r=\min\{\ell+aq,k-1\}\}} .
\end{aligned}
\label{eq:macro-pattern-destination}
\end{equation}
We enumerate the feasible patterns over occupied levels and sum their
weights whenever they yield the same destination,
\begin{equation}
  P_n(C,D)=
  \sum_{m:\,D(C,m)=D} w(m\mid C).
  \label{eq:direct-macro-transition}
\end{equation}
The permutation symmetry established in
Section~\ref{subsec:occupancy-dynamics} ensures that this procedure
evaluates the exact occupancy kernel (see SI section~S2, equations~(S4)-(S8)).

\subsection{Reachable states and sparse matrix construction}
\label{subsec:reachable-state-construction}

We enumerate reachable macrostates by breadth-first search. Starting
from a specified occupancy, we calculate its transition row and add each
previously unseen destination to a queue. The procedure continues until
every discovered state has been processed. The choice of starting
occupancy determines which part of the state space is enumerated.

For the stationary calculation, we start from the reference macrostate
$C_{\mathrm{ref}}$, in which one neighbor has trust $k-1$ and the
remaining $n-1$ neighbors have zero trust. This state can be reached
from every initial occupancy: it suffices to select the same neighbor
on all $p$ draws during each of $k-1$ consecutive steps. Consequently,
every state reachable from $C_{\mathrm{ref}}$ also has a return path to
it, and these states constitute the unique recurrent class
$\mathcal R_n$~\cite{norris1998markov}. A further step in which all draws select the saturated
neighbor leaves $C_{\mathrm{ref}}$ unchanged, so the recurrent class
is aperiodic.

A separate search from the zero-trust occupancy
$C_0=(n,0,\ldots,0)$ identifies the states accessible under zero-trust
initialization. Comparing the two searches gives the transient states
reachable from that initial condition~\cite{norris1998markov},
\begin{equation}
  \mathcal T_n^{(0)}
  =\operatorname{Reach}(C_0)\setminus\mathcal R_n,
\end{equation}
where $\operatorname{Reach}(C_0)$ denotes the set of all states accessible from $C_0$. This distinction matters for the numerical calculation: the search
from $C_0$ includes the initial transient dynamics, whereas the search
from $C_{\mathrm{ref}}$ gives precisely the states that carry
stationary probability (see SI section~S3 and figure~S1).

Each discovered macrostate receives an integer index. With the
row-stochastic convention
\begin{equation}
  (P_n)_{ij}=P_n(C_i,C_j),
\end{equation}
the destinations and probabilities generated from $C_i$ form the
nonzero entries of row $i$. We store the matrix in compressed sparse
row (CSR) format and retain the ordered list of macrostates so that
each entry of the stationary vector can be associated with its
occupancy. For large constructions, row pointers are built
incrementally and the column indices and probabilities are written to
disk-backed arrays. Combinatorial ranks can be used to index
occupancies directly; when only a small fraction of occupancies is
reachable, a dictionary stores indices for the discovered states.
In the parallel implementation, workers calculate individual rows
while state indexing and matrix assembly preserve a common ordering.

\subsection{Stationary distribution and numerical validation}
\label{subsec:stationary-computation}

We compute the stationary distribution by power iteration on the
sparse matrix restricted to $\mathcal R_n$. The initial row vector is
uniform over the recurrent states. At each iteration we compute
\begin{equation}
  \pi^{(t+1)}=\pi^{(t)}P_n
\end{equation}
and normalize the result to unit mass to control numerical drift.
Since the recurrent class is finite, irreducible, and aperiodic, the iteration converges to its unique stationary distribution~\cite{allen2010introduction} (see SI section~S3). Each step requires one sparse matrix-vector multiplication. We terminate the
iteration when
$\|\pi^{(t+1)}-\pi^{(t)}\|_1$ falls below the prescribed tolerance
and check the stationarity residual
\begin{equation}
  r_{\mathrm{stat}}=\|\pi P_n-\pi\|_1
\end{equation}
for the returned vector $\pi$.

We validated the direct occupancy calculation against a reference
implementation based on labeled neighbors. For each source occupancy,
the reference calculation selects a representative microscopic state,
applies the update to the possible draw outcomes, and groups the
resulting states by destination occupancy. The outcomes can be
enumerated as ordered draws or as selection-count vectors
$\boldsymbol{\eta}$. In the latter case, the weight of each vector
includes its multinomial multiplicity
$\frac{p!}{\prod_j\eta_j!}$, as in Eq.~\eqref{eq:trust-selection}.
The independently constructed matrices were compared after matching
their rows and columns by occupancy. Additional checks verified that
each destination contains $n$ neighbors, all transition probabilities
are finite and nonnegative, and each row sums to unity within
numerical tolerance.

\subsection{Computational cost}
\label{subsec:macrostate-cost}

The principal computational cost is generating and storing the
nonzero transitions of the reachable graph. For $k=10$, $a=5$, and
$p=3$, the recorded constructions illustrate how rapidly this cost can
grow with degree (Table~\ref{tab:macrostate-cost}).

\begin{table}[htbp]
\centering
\caption{Reachable-state counts and elapsed construction times for
$k=10$, $a=5$, and $p=3$. Times are rounded to the nearest second.}
\label{tab:macrostate-cost}
\begin{tabular}{rrr}
\hline
Degree $n$ & Reachable macrostates & Construction time (s)\\
\hline
17 & $2\,173\,113$ & $1\,636$\\
18 & $3\,132\,002$ & $2\,494$\\
20 & $5\,530\,913$ & $4\,869$\\
\hline
\end{tabular}
\end{table}

For selected parameter settings, the number of reachable profiles
stabilized as $n$ increased. We tested whether this allowed the
transition support to be reused, matching states through their
positive-level occupancies $(c_1,\ldots,c_{k-1})$, since
$c_0=n-\sum_{\ell>0}c_\ell$ depends on $n$. An unchanged state count
identified a candidate for reuse. We then checked the correspondence
between states and their destinations and recomputed all transition
probabilities for the new degree. In the tested cases, verifying and
reusing the support took longer than constructing the matrix afresh.

Direct trajectory simulation provides a complementary check for
tractable cases. After an initial transient, the fraction of time
spent in a macrostate estimates its stationary probability. Such
frequencies were used during initial validation; the matrix-based
calculation above yields the stationary vector on the full recurrent
class to numerical tolerance.

\section{A capacity bound for collective trust}

In this section we discuss the upper bound on trust in a state reachable from a zero trust state. Because of the trust decay of the model we expect that number of neighbors with non-zero trust has a limit. To illustrate this, suppose that in a state $C$ there are $m(C)$ neighbors with nonzero trust, up to $p$ different neighbors can be selected, and the increase of trust of selected neighbors cannot exceed $p(k-1)$. Trust in all non-selected neighbors decays by one, so the change of total trust after one step cannot exceed
\[
\Delta T \leq p(k-1)-(m(C)-p)\,.
\]
This inequality reflects the competition between two processes.
While reinforcement is limited by the number of interactions
available to an agent at each time step, decay simultaneously
affects all positive-trust relationships that have not been
reinforced. Consequently, when the number of positive-trust
relationships becomes sufficiently large, the loss of trust
through decay necessarily exceeds the gain through reinforcement.

We will make this more precise. We will derive an upper bound on total trust of states that can be reached from the zero-trust state.

Set $N_k(t)=0$. Denote the number of neighbors at time $t$ at $1\leq h \leq k-1$ or greater level of trust with $N_h(t)$. More precisely,
\[
N_h(t)=|\{i:T_i(t)\geq h\}|=\sum_{l=h}^{k-1}c_l(t)
\]
If a neighbor has trust at least $h$ it was selected in the last $k-h$ steps. Otherwise, even trust of $k-1$ would have decayed below $h$. Since at most $p$ distinct neighbors are selected per step
\[
N_h(t) \leq p(k-h)\,.
\]
Total trust at step $t$, $T(t)$, can be calculated in terms of $N_h(t)$ using summation by parts
\[
T(t)=\sum_{h=1}^{k-1}hc_h(t)=\sum_{h=1}^{k-1}h(N_h(t)-N_{h+1}(t))=\sum_{h=1}^{k-1}N_h(t)\,,
\]
so that 
\[
T(t)=\sum_{h=1}^{k-1}N_h(t)\leq\sum_{h=1}^{k-1}p(k-h)=\frac{pk(k-1)}{2}\,.
\]
The bound 
\[
T(t)\leq\frac{pk(k-1)}{2}\,,
\]
can be attained for $n\ge p(k-1)$ by a state that has $p$ neighbors for each trust level from $k-1$ to $1$. This can happen only for maximal $a$ value, $a=k-1$, if in $k-1$ time steps different neighbors were always selected. If $a<k-1$ then the bound cannot be attained and the maximal trust in a state reachable from the zero-trust state is lower.

The bound can be used to further constrain the macrostate-space in a following way. The set of possible macrostates is:
\[
	\mathcal C_n=
	\left\{C=(c_0,\ldots,c_{k-1})\in\mathbb Z_{\geq 0}^{k}:
	\sum_{l=0}^{k-1}c_l=n\right\}. 
\]
The set of macrostates satisfying the upper bound is 

\[
	\mathcal C'_n=
	\left\{C=(c_0,\ldots,c_{k-1})\in\mathbb Z_{\geq 0}^{k}:
	\sum_{l=0}^{k-1}c_l=n,\,\sum_{l=1}^{k-1}lc_l\leq\frac{pk(k-1)}{2}\right\}. 
\]
Denote with $\mathcal C^0_n$ the set of macrostates reachable from the zero-trust state. Then we have inclusions
\[
\mathcal C^0_n\subseteq\mathcal C'_n \subseteq \mathcal C_n\,.
\]

The upper bound on total trust reflects the competition between two
processes operating at different scales. At each time step, an agent can reinforce only a limited number of relationships, whereas trust decays across all remaining relationships with positive trust values. Consequently, increasing
the number of potential interaction partners does not necessarily
increase the amount of trust that an agent can sustain. For a fixed
interaction budget, the upper bound is determined by the number of
available interactions and the maximum lifetime of a relationship
in the absence of reinforcement.

The bound derived above characterizes the maximum amount of trust
permitted by these constraints. The amount of trust typically
maintained by an agent also depends on how frequently previously
selected neighbors are selected again, on the magnitude of the
interaction reward, and on the probability of reaching different
macrostates. To understand how these factors influence the
distribution of trust across relationships, we next examine the
stationary properties of the model for different neighborhood sizes
and interaction parameters.

\section{Stationary trust at finite degree}
The upper bound derived in the previous section constrains the
amount of trust that an agent can sustain, independently of the
size of its neighborhood. However, the probability of repeated
interactions with the same neighbor depends on the neighborhood
size. For a fixed interaction budget, increasing the number of
available partners reduces the probability that an existing
relationship will be reinforced before its trust decays to zero.
We therefore investigate how the interplay between reinforcement
and decay affects the stationary properties of trust as a function
of the neighborhood size.

For any occupancy, $T(C)=\sum_{\ell=0}^{k-1}\ell c_\ell$. The stationary observables are
\begin{align}
 \langle T\rangle&=\sum_{C\in\mathcal C_n}\pi_n(C)\sum_{\ell=0}^{k-1}\ell c_\ell,\\
 \sigma_T&=\left[\sum_C\pi_n(C)(T(C)-\langle T\rangle)^2\right]^{1/2},\\
 H_n&=-\sum_{C:\pi_n(C)>0}\pi_n(C)\log\pi_n(C).
\end{align}

\begin{figure}[htbp]
\centering
\includegraphics[width=1\linewidth]
{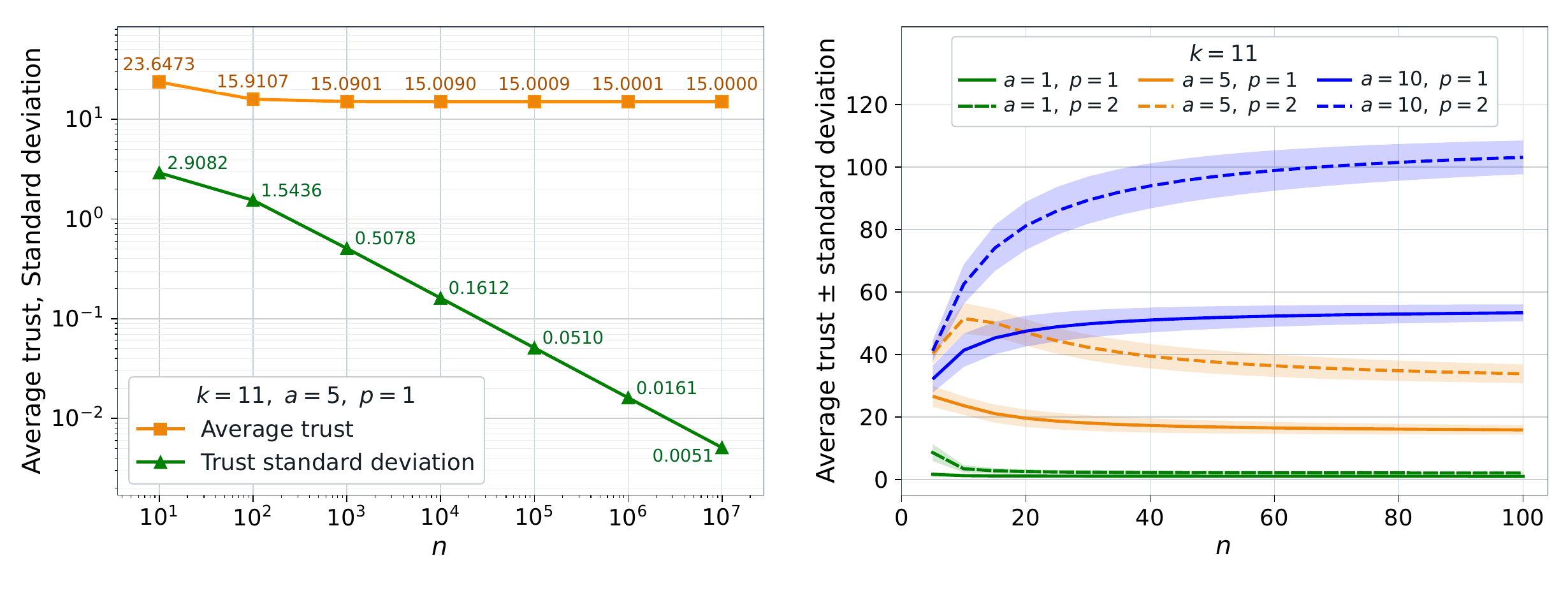}
\caption{Stationary mean and standard deviation of total outgoing trust for
        $k=11$, $a=5$, and $p=1$. Squares approach the limiting total of 15;
        triangles show decreasing fluctuations around the mean (left). Average trust as a function of neighborhood size $n$ for $k=11$,
        with $a\in\{1,5,10\}$ and $p\in\{1,2\}$. Shaded bands indicate the
        average trust $\pm$ one standard deviation. Colours distinguish $a$,
        while line styles distinguish $p$ (right). }
\label{fig:trust_avg}
\end{figure}

These three observables characterize complementary aspects of the stationary dynamics. While $\langle T\rangle$ measures the average amount of trust maintained by an agent, $\sigma_T$ quantifies its fluctuations around the stationary mean. Different macrostates, however, can have the same total trust. For instance, two relationships at trust level two contribute the same amount of total trust as four relationships at trust level one. The stationary entropy $H_n$ captures the uncertainty associated with the occurrence of different trust configurations, including those that are indistinguishable in terms of their total trust. 
For $k=11$, $a=5$, $p=1$, the mean falls from about 23.65 at $n=10$ to 15.09 at $n=10^3$, while the standard deviation falls from about 2.91 to 0.51, see figure~\ref{fig:trust_avg} (left). In this example occasional reinforcement of an active tie can extend its lifetime. With maximal reward, reinforcing an active tie can instead leave a gap at one of the lower occupied levels. The direction from which the mean approaches its limit can therefore depend on the reward (see figure~\ref{fig:trust_avg} (right) and SI section~S5, figures~S2 and~S3).


\begin{figure}[htbp]
\centering
\includegraphics[width=1\linewidth]
{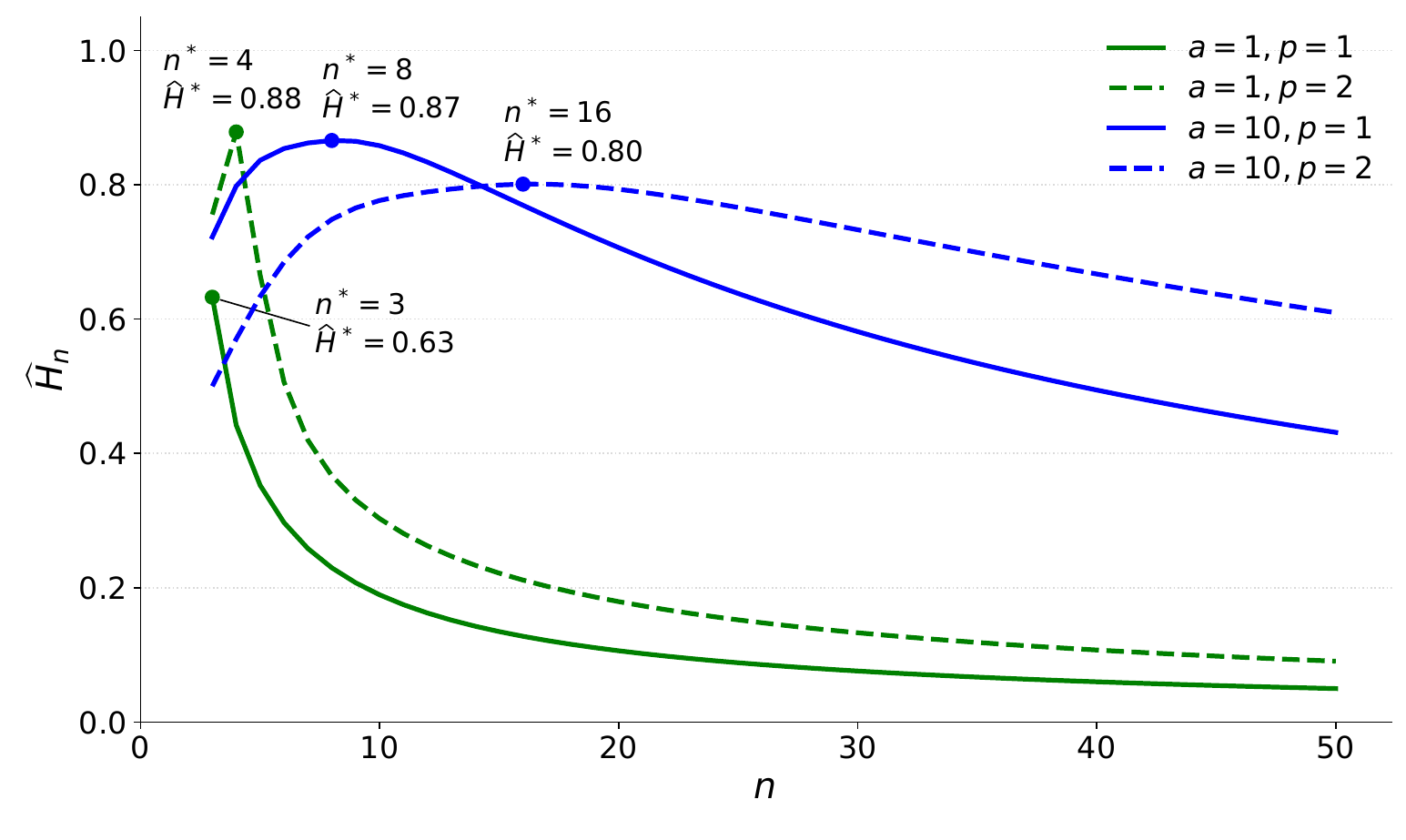}
\caption{Normalized stationary state entropy as a function
of neighborhood size $n$ for $k=11$, two reinforcement
levels $a=1,10$, and two interaction budgets $p=1,2$.
The positions and values of the entropy maxima are indicated.}
\label{fig:entropy}
\end{figure}

The stationary entropy $H_n$ quantifies the uncertainty in the distribution of trust across the neighborhood.
To facilitate comparison across different system sizes
and parameter configurations, we define the normalized stationary entropy
as \(\widehat{H}_n = H_n/\log|\mathcal{R}_n|\), where
\(|\mathcal{R}_n|\) denotes the number of recurrent macrostates. Figure~\ref{fig:entropy} shows the dependence of the
normalized stationary entropy on neighborhood size for $k=11$, two reinforcement levels, $a=1$ and $a=10$, and two interaction budgets, $p=1$ and $p=2$.
For all four parameter combinations, the normalized entropy exhibits a maximum at a finite neighborhood size. For $a=1$, the maximum occurs at $n=3$ and $n=4$
for $p=1$ and $p=2$, respectively. For maximal reinforcement, $a=10$, the corresponding maxima shift to $n=8$ and $n=16$.

The non-monotonic dependence of the normalized entropy on neighborhood size suggests that the diversity of trust configurations is influenced by two competing
mechanisms. Increasing the number of neighbors provides additional possibilities for distributing interactions among different partners. At the same time, it reduces the probability of repeated reinforcement of an existing relationship. At large neighborhood sizes, interactions increasingly involve neighbors with zero trust, favoring the formation of a characteristic occupancy profile. The relative importance of these mechanisms depends on both the interaction budget and the reinforcement strength.

\section{Concentration at large neighborhood size}
Hold $k,a,p$ fixed and increase $n$. Because at most $p(k-1)$ neighbors carry positive trust, the probability of drawing a positive tie or selecting a neighbor twice in one step is $O(1/n)$. With probability $1-O(1/n)$, each of $k-1$ successive steps therefore selects $p$ distinct zero-trust neighbors. A new group enters level $a$ at each step while earlier groups descend by one level. By the end of the window the initial positive ties have either decayed or begun a new lifetime. The occupancy is
\begin{equation}
 c_0^*=n-ap,\qquad c_\ell^*=p\ (1\le\ell\le a),\qquad
 c_\ell^*=0\ (a<\ell<k).
\label{eq:profile}
\end{equation}
The origin of this characteristic profile can be understood by following the evolution of a newly reinforced relationship. In the absence of further interactions, its trust decreases from $a$ to zero in $a$ consecutive time steps. When each interaction involves a distinct zero-trust neighbor, $p$ relationships enter the trust level $a$ at every time step, while previously reinforced relationships move to the next lower trust level. Simultaneously, $p$ relationships at trust level one lose their remaining trust. Once this balance is established, the number of relationships at each positive trust level remains constant, although their identities continuously change.

More explicitly, on the recurrent class, writing $m=n-c_0$ for the number of positive ties and $E$ for a good step (event of selecting $p$ different zero-trust ties), we have for sufficiently large $n$
\begin{align}
 \Pr(E\mid C)&=\prod_{q=0}^{p-1}\left(1-\frac{m+q}{n}\right),\\
 \pi_n(C^*)&\ge\left[\prod_{q=0}^{p-1}\left(1-\frac{p(k-1)+q}{n}\right)\right]^{k-1}.
\end{align}
The second inequality follows from the fact that $C^*$ is reached after $k-1$ consecutive good steps and that the number of neighbors with positive trust is bounded by $p(k-1)$. Since the right-hand side of Eq.~(22) approaches unity as $n$ increases, we obtain
\begin{equation}
\lim_{n\to\infty}\pi_n(C^*)=1.
\end{equation}
Consequently, the stationary probability becomes concentrated on a single macrostate. The corresponding stationary entropy vanishes in the large-neighborhood limit,
\begin{equation}
\lim_{n\to\infty}H_n=0.
\end{equation}
The concentration of stationary probability on $C^*$ and the vanishing of the stationary entropy are proved in SI section~S4, equations~(S15)-(S17).

\begin{figure}[htbp]
\centering
\includegraphics[width=1\linewidth]
{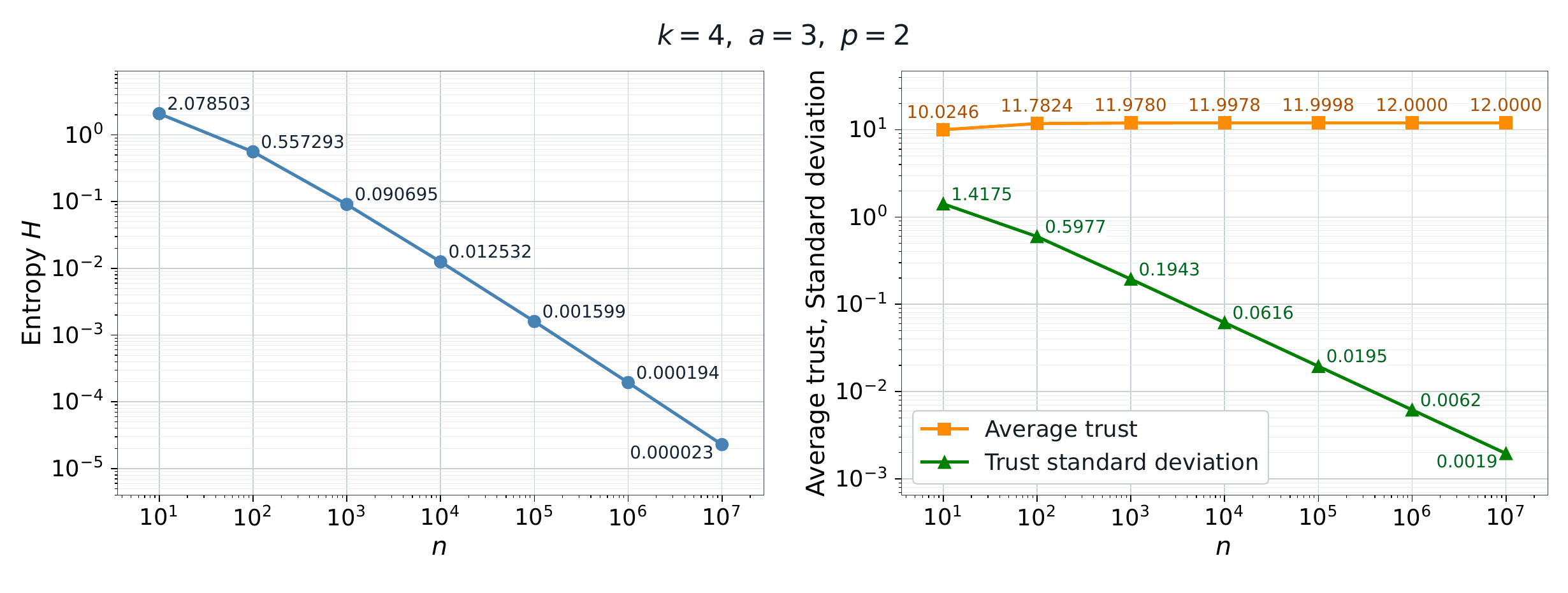}
\caption{Large-neighborhood behavior of stationary trust
for $k=4$, $a=3$, and $p=2$. Stationary state entropy (left).
Mean and standard deviation of total trust (right). The stationary entropy and
the standard deviation of total trust decrease with
neighborhood size, while the mean total trust approaches
the predicted limiting value $T^*=12$.}
\label{fig:concentration}
\end{figure}

Figure~\ref{fig:concentration} illustrates the
large-neighborhood behavior of stationary trust for
$k=4$, $a=3$, and $p=2$. As the neighborhood size
increases from $10$ to $10^7$, the stationary entropy
decreases by approximately five orders of magnitude.
Over the same range, the mean total trust approaches
12, while its standard deviation decreases towards zero.

The numerical results for different combinations of $k$, $a$, and $p$ show that the standard deviation of total trust can be described over the investigated range by a power law,
\begin{equation}
\sigma_T(n)=Kn^\beta.
\end{equation}
The fitted exponents range from $-0.5001$ to $-0.4984$ (SI section~S6, table~S1), indicating a similar scaling of trust fluctuations across the investigated parameter combinations.

An interesting consequence of these results is the coexistence of stochastic microscopic dynamics and an increasingly predictable macroscopic state. The selection of interaction partners remains random, and the identities of neighbors with positive trust continuously change. Nevertheless, the distribution of trust across the neighborhood becomes increasingly concentrated around a single macrostate.

\section{Discussion and Conclusions}

\label{sec:discussion}

A stable distribution of trust can emerge even as the identities of trusted partners change. The mechanism becomes clear when the number of neighbors grows while the interaction budget remains fixed. A contact then typically reaches a neighbor whose trust is zero and raises it to level $a$. In the absence of further contact, that tie passes through levels $a-1,\ldots,1$ before returning to zero. With $p$ distinct ties entering level $a$ at each step, the ties at level $\ell$ are those reinforced $a-\ell$ steps earlier. The concentration of the stationary distribution on $p$ ties at each positive level from $1$ to $a$ thus reflects the balance between the rate at which ties are reinforced and the time they spend at each level.

This interpretation clarifies the distinction between the capacity bound and the stationary mean. The bound $pk(k-1)/2$ follows from the longest time a tie can remain positive after reaching the maximum trust level $k-1$. The limiting mean $pa(a+1)/2$ is determined by the sequence of trust levels following a single contact with a zero-trust neighbor. For example, when $k=11$, $a=5$, and $p=1$, the general upper bound is $55$, whereas the stationary mean approaches $5+4+3+2+1=15$. The two expressions coincide for maximal reinforcement, $a=k-1$, when a single contact takes a tie directly to the highest trust level.

At finite degree, a neighbor can be selected again while its trust is still positive. The effect of such a contact depends on the reward and on how close the tie is to the upper trust limit. For $k=11$, $a=5$, and $p=1$, repeated reinforcement can raise trust above level five and extend the lifetime of the tie. In this case, the stationary mean approaches its large-degree limit from above (figure~\ref{fig:trust_avg}, right). With maximal reinforcement, the first contact already brings a tie to the ceiling. Selecting it again renews that tie, while the same selection directed to a zero-trust neighbor would bring an additional tie to the highest level. These two effects explain why the reward matters for the dependence of total trust on neighborhood size.

Fluctuations in total trust and fluctuations in its distribution capture different aspects of the stationary dynamics. Several occupancy profiles can have the same total trust, so a small $\sigma_T$ alone does not establish that a particular profile predominates. The stationary entropy provides complementary information about the diversity of trust configurations. For the
parameter combinations shown in figure~\ref{fig:entropy}, the normalized entropy reaches a maximum at a finite neighborhood size. The position of this maximum depends on both the reinforcement strength and the interaction budget. At large neighborhood sizes, the concentration of stationary probability on a single profile accounts for the vanishing occupancy entropy. Partner selection
remains stochastic throughout this limit.

The social interpretation of these results concerns the outgoing relationships of one individual. Empirical and simulated online forums can exhibit similar core--periphery structure while differing in how frequently the same partners  interact~\cite{tomasevic_forum_2026}. The model isolates one consequence of this distinction: the frequency with which a partner is contacted again during the lifetime of a tie affects how trust is distributed across the neighborhood. Uniform partner selection and independent choices by different agents make this neighborhood description exact. Allowing the probability of future contact to depend on accumulated trust would introduce feedback between tie strength and partner choice. Allowing it to depend on a partner's response would also couple the two directions of a relationship, providing a way to study how reciprocity contributes to trust at the group scale.


\suppdata{The Supporting Information contains the proof of strong lumpability, the derivation of the macrostate transition probabilities, the proofs of recurrence, transience and convergence, and the proof of vanishing stationary entropy. It also includes additional figures illustrating the effect of reinforcement on stationary trust and power-law fits of trust fluctuations.}

\section*{Data and code availability}

The code used to obtain the numerical results presented in this study, together with a subset of the numerical data, is publicly available at
\url{https://github.com/Ksenija29/markov-chain-trust-model}.
Due to its size, the complete numerical dataset is available from the corresponding author upon reasonable request.

\section*{Use of generative AI}

During the preparation of this work, the authors used Perplexity (Perplexity AI) and ChatGPT (OpenAI) for coding assistance and for language editing of text written by the authors. The tool was not used to generate data, results, or scientific content. The authors reviewed, tested, and edited all AI-assisted code and text, and take full responsibility for the content of the publication.

\section*{Acknowledgments}

/ This
research was supported by the Science Fund of the Republic of Serbia, No. 7416, Topology-derived methods for the analysis of collective trust dynamics - CTRUST. Data processing was performed on the PARADOX-IV supercomputing facility at the Scientific Computing Laboratory, National Center of Excellence for the Study of Complex Systems, Institute of Physics Belgrade.

\bibliographystyle{unsrt}
\bibliography{references}

@book{norris1998markov,
  title={Markov Chains},
  author={Norris, J.R.},
  isbn={9780521633963},
  lccn={96031570},
  series={Cambridge Series in Statistical and Probabilistic Mathematics},
  year={1998},
  publisher={Cambridge University Press}
}

@book{banisch2015markov,
  title={Markov Chain Aggregation for Agent-Based Models},
  author={Banisch, S.},
  isbn={9783319248776},
  series={Understanding Complex Systems},
  year={2015},
  publisher={Springer International Publishing}
}

@book{kemeny1976finite,
  title     = {Finite Markov Chains},
  author    = {Kemeny, John G. and Snell, J. Laurie},
  year      = {1976},
  publisher = {Springer},
  address   = {New York}
}

@book{allen2010introduction,
  author    = {Allen, Linda J. S.},
  title     = {An Introduction to Stochastic Processes with Applications to Biology},
  edition   = {2},
  publisher = {Chapman and Hall/CRC},
  year      = {2010},
  isbn      = {9781439818824}
}

@article{simon_exact_2011,
	title = {Exact epidemic models on graphs using graph-automorphism driven lumping},
	volume = {62},
	issn = {0303-6812},
	url = {https://pmc.ncbi.nlm.nih.gov/articles/PMC7079990/},
	doi = {10.1007/s00285-010-0344-x},
	number = {4},
	urldate = {2026-11-20},
	journal = {Journal of Mathematical Biology},
	author = {Simon, Péter L. and Taylor, Michael and Kiss, Istvan Z.},
	year = {2011},
	pages = {479--508},
}

@article{khudabukhsh_approximate_2019,
	title = {Approximate lumpability for {Markovian} agent-based models using local symmetries},
	volume = {56},
	issn = {0021-9002, 1475-6072},
	url = {https://www.cambridge.org/core/journals/journal-of-applied-probability/article/approximate-lumpability-for-markovian-agentbased-models-using-local-symmetries/A4B603163980ECC39DAC52A2477D6412},
	doi = {10.1017/jpr.2019.44},
	language = {en},
	number = {3},
	urldate = {2026-11-20},
	journal = {Journal of Applied Probability},
	author = {KhudaBukhsh, Wasiur R. and Auddy, Arnab and Disser, Yann and Koeppl, Heinz},
	month = sep,
	year = {2019},
	pages = {647--671},
}

@article{banisch_agent_2012,
	title = {Agent based models and opinion dynamics as {Markov} chains},
	volume = {34},
	issn = {0378-8733},
	url = {https://www.sciencedirect.com/science/article/pii/S0378873312000378},
	doi = {10.1016/j.socnet.2012.06.001},
	number = {4},
	urldate = {2026-11-20},
	journal = {Social Networks},
	author = {Banisch, Sven and Lima, Ricardo and Araújo, Tanya},
	month = oct,
	year = {2012},
	pages = {549--561},
}

@article{banisch_markov_2015,
	title = {Markov chain aggregation for simple agent-based models on symmetric networks: the voter model},
	volume = {18},
	issn = {0219-5259},
	shorttitle = {Markov chain aggregation for simple agent-based models on symmetric networks},
	url = {https://www.worldscientific.com/doi/abs/10.1142/S0219525915500113},
	doi = {10.1142/S0219525915500113},
	number = {03n04},
	urldate = {2026-11-20},
	journal = {Advances in Complex Systems},
	publisher = {World Scientific Publishing Co.},
	author = {Banisch, Sven and Lima, Ricardo},
	month = may,
	year = {2015},
	pages = {1550011},
}

@article{banisch_probabilistic_2014,
	title = {The {Probabilistic} {Structure} of {Discrete} {Agent}-{Based} {Models}},
	volume = {3},
	issn = {2164-6414},
	url = {https://lhscientificpublishing.com/index.php/DNC/article/view/2037},
	doi = {10.5890/DNC.2014.09.005},
	language = {en},
	number = {3},
	urldate = {2026-11-20},
	journal = {Discontinuity, Nonlinearity, and Complexity},
	author = {Banisch, Sven},
	month = sep,
	year = {2014},
	pages = {281--292},
}

@article{lorenz_consensus_2006,
	title = {Consensus {Strikes} {Back} in the {Hegselmann}-{Krause} {Model} of {Continuous} {Opinion} {Dynamics} {Under} {Bounded} {Confidence}},
	volume = {9},
	url = {https://ideas.repec.org//a/jas/jasssj/2005-34-2.html},
	language = {en},
	number = {1},
	urldate = {2026-11-24},
	journal = {Journal of Artificial Societies and Social Simulation},
	publisher = {Journal of Artificial Societies and Social Simulation},
	author = {Lorenz, Jan},
	year = {2006},
	pages = {1--8},
}

@inproceedings{josang_continuous_2008,
	address = {Boston, MA},
	title = {Continuous {Ratings} in {Discrete} {Bayesian} {Reputation} {Systems}},
	isbn = {978-0-387-09428-1},
	doi = {10.1007/978-0-387-09428-1_10},
	language = {en},
	booktitle = {Trust {Management} {II}},
	publisher = {Springer US},
	author = {Jøsang, Audun and Luo, Xixi and Chen, Xiaowu},
	editor = {Karabulut, Yücel and Mitchell, John and Herrmann, Peter and Jensen, Christian Damsgaard},
	year = {2008},
	pages = {151--166},
}

@article{adewuyi_ctrust_2019,
	title = {{CTRUST}: {A} {Dynamic} {Trust} {Model} for {Collaborative} {Applications} in the {Internet} of {Things}},
	volume = {6},
	shorttitle = {{CTRUST}},
	url = {https://researchprofiles.herts.ac.uk/en/publications/ctrust-a-dynamic-trust-model-for-collaborative-applications-in-th/},
	doi = {10.1109/JIOT.2019.2902022},
	language = {English},
	number = {3},
	urldate = {2026-11-24},
	journal = {IEEE Internet of Things Journal},
	publisher = {Institute of Electrical and Electronics Engineers (IEEE)},
	author = {Adewuyi, Anuoluwapo A. and Cheng, Hui and Shi, Qi and Cao, Jiannong and MacDermott, Áine and Wang, Xingwei},
	month = jun,
	year = {2019},
	pages = {5432--5445},
}

@article{kumar_digital_2022,
	title = {Digital society social interactions and trust analysis model},
	volume = {8},
	issn = {2376-5992},
	url = {https://pmc.ncbi.nlm.nih.gov/articles/PMC10280257/},
	doi = {10.7717/peerj-cs.1129},
	urldate = {2026-11-24},
	journal = {PeerJ Computer Science},
	author = {Kumar, Aseem and Malik, Arun and Batra, Isha and Ahmad, Naveed and Johar, Sumaira},
	month = dec,
	year = {2022},
	pages = {e1129},
}

@article{morarescu_opinion_2011,
	title = {Opinion {Dynamics} {With} {Decaying} {Confidence}: {Application} to {Community} {Detection} in {Graphs}},
	volume = {56},
	issn = {1558-2523},
	shorttitle = {Opinion {Dynamics} {With} {Decaying} {Confidence}},
	url = {https://ieeexplore.ieee.org/document/5645673},
	doi = {10.1109/TAC.2010.2095315},
	number = {8},
	urldate = {2026-11-24},
	journal = {IEEE Transactions on Automatic Control},
	author = {Morarescu, Irinel-Constantin and Girard, Antoine},
	month = aug,
	year = {2011},
	pages = {1862--1873},
}

@inproceedings{lumbreras_applying_2012,
	address = {USA},
	series = {{ASONAM} '12},
	title = {Applying {Trust} {Metrics} {Based} on {User} {Interactions} to {Recommendation} in {Social} {Networks}},
	isbn = {978-0-7695-4799-2},
	url = {https://dl.acm.org/doi/10.1109/ASONAM.2012.200},
	doi = {10.1109/ASONAM.2012.200},
	urldate = {2026-11-24},
	booktitle = {Proceedings of the 2012 {International} {Conference} on {Advances} in {Social} {Networks} {Analysis} and {Mining} ({ASONAM} 2012)},
	publisher = {IEEE Computer Society},
	author = {Lumbreras, Alberto and Gavaldà, Ricard},
	month = aug,
	year = {2012},
	pages = {1159--1164},
}

@book{sen_social,
  author = {Sen, Parongama and Chakrabarti, Bikas K.},
  title = {Sociophysics: An Introduction},
  publisher = {Oxford University Press},
  address = {Oxford},
  year = {2014},
  isbn = {9780199662456}
}

@article{santo_social,
  author = {Castellano, Claudio and Fortunato, Santo and Loreto, Vittorio},
  title = {Statistical physics of social dynamics},
  journal = {Reviews of Modern Physics},
  volume = {81},
  number = {2},
  pages = {591--646},
  year = {2009},
  doi = {10.1103/RevModPhys.81.591}
}

@article{tomasevic_forum_2026,
  author = {Toma{\v{s}}evi{\'c}, Aleksandar and Cvetkovi{\'c}, Darja and Major, Sara and Maleti{\'c}, Slobodan and An{\dj}elkovi{\'c}, Miroslav and Vrani{\'c}, Ana and Stupovski, Boris and Vudragovi{\'c}, Du{\v{s}}an and Bogojevi{\'c}, Aleksandar and Mitrovi{\'c} Dankulov, Marija},
  title = {Towards operational validation of {LLM}-agent social simulations: a replicated study of a {Reddit}-like technology forum},
  journal = {EPJ Data Science},
  volume = {15},
  pages = {72},
  year = {2026},
  doi = {10.1140/epjds/s13688-026-00674-x}
}

@article{miritello2013limited,
  title={Limited communication capacity unveils strategies for human interaction},
  author={Miritello, Giovanna and Lara, Rub{\'e}n and Cebrian, Manuel and Moro, Esteban},
  journal={Scientific Reports},
  volume={3},
  pages={1950},
  year={2013},
  publisher={Nature Publishing Group},
  doi={10.1038/srep01950}
}

@article{iniguez2023universal,
  title={Universal patterns in egocentric communication networks},
  author={I{\~n}iguez, Gerardo and Heydari, Sara and Kert{\'e}sz, J{\'a}nos and Saram{\"a}ki, Jari},
  journal={Nature Communications},
  volume={14},
  number={1},
  pages={5217},
  year={2023},
  publisher={Nature Publishing Group},
  doi={10.1038/s41467-023-40888-5}
}

@article{saramaki2014persistence,
  title={Persistence of social signatures in human communication},
  author={Saram{\"a}ki, Jari and Leicht, EA and L{\'o}pez, Eduardo and Roberts, Sam GB and Reed-Tsochas, Felix and Dunbar, Robin IM},
  journal={Proceedings of the National Academy of Sciences},
  volume={111},
  number={3},
  pages={942--947},
  year={2014},
  publisher={National Academy of Sciences},
  doi={10.1073/pnas.1308540110}
}
\end{document}